\pdfoutput=1
\documentclass[11pt]{article}
\usepackage{defs}

\title{Explicit Lower Bounds on Multiplicative Complexity}
\author{
   Grigorii Braulov$^{*,\dagger}$
   \and
   Nikolai Chukhin$^{*}$
   \and
   Alexander S. Kulikov$^{*}$
   \and
   Maksim Levitskii$^{*,\dagger}$
   \and
   Georgie Levtsov$^{*,\dagger}$
   \and
   Ivan Mihajlin$^{*}$
   \and
   Alexander V. Smal$^{*}$
}
\date{\small
   $^{*}$JetBrains Research\qquad
   $^{\dagger}$Neapolis University Pafos
}

\begin{document}
\maketitle

\begin{abstract}
	The \emph{multiplicative complexity} $\MC(f)$ of~a~Boolean function $f\colon\F_2^n\to\F_2$ is~the minimum number of~binary AND gates in~a~circuit over $\{\land,\oplus\}$ with negations on~wires computing~$f$ (equivalently, the minimum number of~nonlinear gates in~a~circuit over the full binary basis).
	By~a~counting argument, almost all $n$-bit Boolean functions have multiplicative complexity $\Theta(2^{n/2})$.
	Yet, surprisingly, in~the nearly four decades since Mirwald and Schnorr~(1987) and Schnorr~(1988), the best known lower bound for an~explicit family of~Boolean functions remained $n-1$.
	This bound is~already attained by~the $n$-bit conjunction $x_1\land\cdots\land x_n$, and not even a~lower bound of~$n$ was known.

	We~prove a~lower bound $\MC(f_n)\ge\frac{3}{2}n-O(\log n)$ for an~explicit family of~Boolean functions $f_n\colon\F_2^n\to\F_2$ in~$\cc{P}$.
	Specifically, we~show that every $k$-directional affine disperser $f\colon\F_2^n\to\F_2$ satisfies $\MC(f)\ge\frac{3}{2}n-k$, and apply this to~the explicit $O(\log n)$-directional affine dispersers of~Li~and Zhong~(2024).
	Combining our lower bound with an~output-elimination argument of~Boyar and Find~(2018), we~also obtain an~explicit polynomial-time computable multi-output family $F_n\colon\F_2^n\to\F_2^n$ with $\MC(F_n)\ge\frac{5}{2}n-O(\log n)$, improving their $2n-3$ lower bound.
\end{abstract}

\section{Boolean Circuits and Multiplicative Complexity}
\label{sec:introduction}

A~\emph{Boolean circuit} over the full binary basis $B_2$ (the set of~all sixteen binary Boolean functions) is~a~directed acyclic graph whose sources are labeled by~the input variables $x_1,\ldots,x_n$ or~constants and whose internal vertices, called \emph{gates}, each have in-degree two and are labeled by~a~function from~$B_2$, with a~designated output gate.
The \emph{size} of~a~circuit is~the number of~its gates.
By~a~counting argument of~Shannon~\cite{Sha49}, almost all Boolean functions $f\colon\F_2^n\to\F_2$ require circuits of~size $\Theta(2^n/n)$.
Yet, for explicit functions in~$\cc{P}$ or~$\cc{NP}$, proving even superlinear circuit lower bounds has been a~notorious challenge for decades.
Using gate elimination, Schnorr~\cite{Sch74} proved a~lower bound of~$2n$, Paul~\cite{Pau77} reached $2.5n$, and Blum~\cite{Blu84} established $3n-o(n)$ in~1984.
Nearly three decades later, Demenkov and Kulikov~\cite{DK11} gave an~elementary proof of~$3n-o(n)$ for \emph{affine dispersers}, functions that remain nonconstant on~every affine subspace of~sufficiently large dimension~\cite{BK12}.
This affine-disperser framework drove the subsequent improvements to~$(3+1/86)n-o(n)$~\cite{FGHK23}, to~$3.1n-o(n)$ by~Li~and Yang~\cite{LY22}, and very recently to~$4n-O(\log n)$ by~Mishra and Santhanam~\cite{MS26} (using explicit affine dispersers of~dimension $O(\log n)$~\cite{Li23}).
Bypassing gate elimination (which faces limitations~\cite{GHKK18}), McGuire, Schlesinger, and Williams~\cite{MSW26} proved a~$4.5624 n$ lower bound via the cutwidth of~cubic graphs and sumset extractors~\cite{Li23,CL22}.
Shortly thereafter, OpenAI~\cite{Ope26} announced a~proof that the exponent of~matrix multiplication is~$9/4$; an~intermediate theorem of~this work~\cite[Theorem~2.2]{Ope26} implies, for some constant $\sigma>0$, a~superlinear circuit lower bound of~$n\log^\sigma n$ for the element distinctness problem, which lies in~$\cc{P}$.

\paragraph{Multiplicative complexity.}
The \emph{multiplicative complexity} $\MC(f)$ of~a~Boolean function $f\colon\F_2^n\to\F_2$ is~the minimum number of~binary AND gates in~a~circuit over $\{\land,\oplus\}$ computing~$f$, with no~limit on~the number of~XOR gates or~negations on~wires.
Viewing Boolean values as~elements of~$\F_2$, AND computes multiplication and XOR computes addition, so~$\MC(f)$ separates linear algebra from nonlinearity by~counting only multiplications while allowing arbitrary $\F_2$-linear operations.
Equivalently, since every gate in~$B_2$ is~either affine or~of~the form $((u\oplus\alpha)\land(v\oplus\beta))\oplus\gamma$ for some $\alpha,\beta,\gamma\in\F_2$, $\MC(f)$ is~the minimum number of~nonlinear gates in~a~$B_2$-circuit computing~$f$.

Multiplicative complexity was studied early on~by~Nechiporuk~\cite{Nec62} and developed systematically by~Mirwald and Schnorr~\cite{MS87,MS92} and Schnorr~\cite{Sch88}.
It~plays a~central role in~cryptography~-- including secure multiparty computation~\cite{KS08}, fully homomorphic encryption~\cite{ARSTZ15}, side-channel masking~\cite{GR16}, and symmetric-key design~\cite{BP08,BFP16,BF18,BCTP19}; as~well as~in~quantum circuit synthesis~\cite{MSCRM19}.
From a~complexity-theoretic perspective, $\MC(f)$ isolates the nonlinearity of~$f$ (it~is~invariant under invertible affine transformations and equals half the rank on~quadratic forms~\cite{MS92}) and connects directly to~general $B_2$-circuit lower bounds~\cite{KK10} and meta-complexity~\cite{Fin14}.

\paragraph{The $n-1$ barrier.}
One can show that the multiplicative complexity of~a~random $n$-bit Boolean function is~$\Theta(2^{n/2})$~\cite{Nec62,BPP00,Ser13}.
It~is~therefore surprising (and perhaps depressing) that, after nearly four decades of~work since Mirwald and Schnorr~\cite{MS87} and Schnorr~\cite{Sch88}, no~lower bound strictly larger than $n-1$ was known for any explicit family of~single-output Boolean functions (for fixed $n$, S{\"o}nmez Turan and Peralta~\cite{TP14} showed $\MC(f)\le n-1$ for all $n\le5$, whereas {\c{C}}alik, S{\"o}nmez Turan, and Peralta~\cite{CTP19} exhaustively classified all $6$-variable Boolean functions and exhibited specific functions with $\MC(f)=6$).
In~other words, as~$n$ grows, the~best known lower bound on~multiplicative complexity was attained by~the~$n$-bit conjunction function $x_1\land\cdots\land x_n$, whose multiplicative complexity is~already $n-1$.

Every previously known lower-bound technique hits a~hard ceiling at~$n-1$.
By~a~natural argument of~Schnorr~\cite{Sch88}, $\MC(f)\ge\deg(f)-1$, where $\deg(f)$ is~the degree of~$f$ as~a~multilinear polynomial over~$\F_2$, and $\deg(f)\le n$ always.
A~second classical argument, due to~Boyar and Peralta~\cite{BP08} (see also~\cite{BFP16,BF18}), uses the fact that fixing one affine input of~each AND gate to~a~constant reduces any circuit with $s$ AND gates to~an~affine function on~an~affine subspace of~dimension $n-s$.
Since every Boolean function is~affine on~every one-dimensional affine subspace, this restriction property can never yield a~bound beyond $n-1$, even for an~optimal affine disperser.
A~third route uses the observation of~\cite{CP18} that a~circuit with $s$ AND gates can be~evaluated by~a~parity decision tree of~depth at~most $s+1$, giving $\MC(f)\ge D_\oplus(f)-1$; since $D_\oplus(f)\le n$, this too cannot pass $n-1$.
Symmetric Boolean functions cannot substantially surpass this barrier, because every symmetric function has $\MC(f)\le n+O(\sqrt{n})$~\cite{BPP00,BP08,BCTP19}.
Until now, explicit lower bounds exceeding $n-1$ for growing $n$ were known only for \emph{multi-output} functions $F\colon\F_2^n\to\F_2^n$, where Boyar and Find~\cite{BF18} proved $\MC(F)\ge2n-3$ (later shown to~be~tight by~H{\"a}ner~\cite{Han23}) and $2.32n$ for restricted $\Sigma\Pi\Sigma$ circuits.

\paragraph{From affine dispersers to~directional affine dispersers.}
While ordinary affine dispersers drove decades of~progress on~general $B_2$-circuits~\cite{DK11,FGHK23,LY22,MS26}, they stop at~$n-1$ for multiplicative complexity.
To~break past $n-1$, we~use a~stronger pseudorandom primitive: a~\emph{$k$-directional affine disperser}, a~function $f\colon\F_2^n\to\F_2$ whose directional derivative $D_h f(x)=f(x)+f(x+h)$ is~nonconstant on~every affine subspace $V\subseteq\F_2^n$ of~dimension at~least $k$ and every nonzero direction $h\in V-V$.
Introduced by~Gryaznov, Pudl{\'a}k, and Talebanfard~\cite{GPT22} to~prove lower bounds against strongly read-once linear branching programs, directional affine extractors were constructed explicitly for sublinear $k$ by~Li~and Zhong~\cite{LZ24ccc}, and down to~$k=O(\log n)$ in~\cite{LZ24}.
Notably, these stronger affine pseudorandom objects, alongside sumset extractors~\cite{CL22,Li23}, have recently unlocked lower bounds across several computational models where ordinary affine dispersers stall: optimal $2^{n-O(\log n)}$ lower bounds for standard and strongly read-once linear branching programs~\cite{CL23,Li23} as~well as~average-case hardness of~$\cc{AC}^0$ against read-once branching programs~\cite{LZ24ccc}; nearly maximal lower bounds for oblivious degree-$2$ and local decision trees~\cite{GG26}; lower bounds for weakly read-once linear branching programs, non-oblivious low-degree and local decision trees, and resolution over parities~\cite{LZ26}; and the $4.5624n$ $B_2$-circuit lower bound of~McGuire, Schlesinger, and Williams~\cite{MSW26}.

\subsection{Our Results}
\label{sec:results}

In~this paper, we~establish the first explicit multiplicative complexity lower bound exceeding $n-1$ for a~family of~single-output Boolean functions, along with an~improved lower bound for multi-output functions.
Our main result proves a~lower bound on~the multiplicative complexity of~directional affine dispersers.

\begin{restatable}{theorem}{circuitlowerbound}
\label{thm:intro-circuit}
	If~$f\colon\F_2^n\to\F_2$ is~a~$k$-directional affine disperser, then
	\[ \MC(f)\ge\frac{3}{2}n-k. \]
	In~particular, there exists an~explicit family of~Boolean functions $f_n\colon\F_2^n\to\F_2$ in~$\cc{P}$ such that
	\[ \MC(f_n)\ge\frac{3}{2}n-O(\log n). \]
\end{restatable}

The explicit family is~obtained from the~construction of~Li~and Zhong~\cite{LZ24}.
Combining~\Cref{thm:intro-circuit} with~an~output-elimination argument of~Boyar and Find~\cite{BF18} yields a~lower bound for~multi-output functions $F\colon\F_2^n\to\F_2^n$.

\begin{restatable}{corollary}{multioutputlowerbound}
\label{cor:intro-multioutput}
	For every $n\ge 2$ and $k\le n-1$, if~$f\colon\F_2^n\to\F_2$ is~a~$k$-directional affine disperser, then the function $F(x)=(x_1 f(x),\ldots,x_n f(x))$ satisfies
	\[ \MC(F)\ge\frac{5}{2}(n-1)-k. \]
	In~particular, there exists an~explicit polynomial-time computable family of~functions $F_n\colon\F_2^n\to\F_2^n$ such that
	\[ \MC(F_n)\ge\frac{5}{2}n-O(\log n). \]
\end{restatable}

\Cref{cor:intro-multioutput} improves the~best known explicit lower bound for~multi-output functions from~${2n-3}$~\cite{BF18} to~$\frac{5}{2}n-O(\log n)$.

\subsection{Proof Overview}
\label{sec:overview}

Below, we~describe the main ideas behind \Cref{thm:intro-circuit} and~\Cref{cor:intro-multioutput} in~greater detail.

Recall the standard argument of~\cite{BP08} for a~circuit computing $f\colon\F_2^n\to\F_2$ with $s$ AND gates.
In~topological order, the first AND gate computes $A(x)B(x)$ for affine functions $A$ and~$B$, so~restricting to~the affine hyperplane $\{x\colon A(x)=0\}$ turns this gate into~$0$ while reducing the dimension by~at~most~$1$.
Repeating this for all $s$ AND gates yields an~affine subspace $V\subseteq\F_2^n$ of~dimension $n-s$ on~which $f|_V$ is~affine (\Cref{lem:affine-restriction}).
Imposing one further affine equation makes $f$ constant on~an~affine subspace of~dimension $n-s-1$; thus, if~$f$ is~an~affine disperser of~dimension~$k$, we~must have $n-s-1<k$, so~$s\ge n-k$.
In~our argument, instead of~eliminating every AND gate, we~stop after the first $n-k$ gates and use the remaining gates to~force a~constant \emph{directional derivative}.

Let $f\colon\F_2^n\to\F_2$ be~a~$k$-directional affine disperser, and take an~optimal circuit for~$f$ with $n-k+r$ AND gates.
Informally, we~split the circuit into a~lower part with the first $n-k$ AND gates and an~upper part with the last $r$ AND gates.
The lower part passes only $2r+1$ bits upward: two inputs for each of~the $r$ upper AND gates, plus one extra bit added directly to~the final output (since the output may also XOR wires from the lower part that bypass the last $r$ AND gates).
Formally, we~write $f(x)=c(x)+S(T(x))$, where $T\colon\F_2^n\to\F_2^{2r}$ computes the $2r$ bits feeding the upper AND gates, and $c\colon\F_2^n\to\F_2$ is~the direct output bit (\Cref{lem:circuit-decomposition}).

Our goal is~to~show that $2r\ge n$, which yields $r\ge n/2$ and hence $\MC(f)\ge\frac{3}{2}n-k$.
Suppose toward a~contradiction that $2r<n$; then by~the pigeonhole principle there exist distinct inputs $a,b\in\F_2^n$ with $T(a)=T(b)$.
Because $(T,c)$ has only $n-k$ AND gates, the restriction argument of~\cite{BP08} explained above (\Cref{lem:affine-restriction}) makes $(T,c)$ affine on~a~$k$-dimensional affine subspace, but that subspace may miss $a$ and~$b$.
Our key step (\Cref{lem:pair-preserving-restriction}) strengthens this restriction so~that the resulting $k$-dimensional affine subspace $V$ still contains both $a$ and~$b$.
Then, on~$V$, since $T|_V$ is~affine and $T(a)=T(b)$, shifting any $x\in V$ by~the nonzero direction $h=a-b\in V-V$ leaves $T(x)$ unchanged.
Consequently, the entire upper part $S(T(x))$ cancels in~$D_h f(x)=f(x)+f(x+h)=c(x)+c(x+h)$, which is~constant on~$V$ since $c|_V$ is~affine~-- contradicting that $f$ is~a~$k$-directional affine disperser.

To~extend this to~the multi-output function $F(x)=(x_1 f(x),\ldots,x_n f(x))$ (\Cref{cor:intro-multioutput}), consider an~optimal circuit for~$F$ with $s$ AND gates.
Every output is~a~linear combination of~these AND gates plus an~affine function of~$x$, so~$n-1$ homogeneous linear equations on~$\lambda\in\F_2^n$ suffice to~make the coefficients of~the last $n-1$ AND gates vanish in~$\lambda\cdot F=\sum_i\lambda_iF_i$.
Hence there is~a~nonzero $\lambda$ such that $(\lambda\cdot F)(x)=\langle\lambda,x\rangle f(x)$ is~computed by~the first $s-n+1$ AND gates alone, that~is, $\MC(\lambda\cdot F)\le s-n+1$.
On~the other hand, on~the affine hyperplane $\{x\colon\langle\lambda,x\rangle=1\}$ the function $\lambda\cdot F$ coincides with~$f$, and the restriction of~$f$ to~this hyperplane is~a~$k$-directional affine disperser on~$n-1$ variables.
Since restricting to~a~hyperplane does not increase multiplicative complexity, \Cref{thm:intro-circuit} gives $\MC(\lambda\cdot F)\ge\frac{3}{2}(n-1)-k$.
Combining the two bounds yields $\MC(F)=s\ge(n-1)+\frac{3}{2}(n-1)-k=\frac{5}{2}(n-1)-k$.

\section{Preliminaries}
\label{sec:preliminaries}

\paragraph{Notation.}
Throughout the paper, logarithms are taken to~base two, and for a~positive integer $n$ we~write $[n]=\{1,\ldots,n\}$.
We~denote the inner product over $\F_2$ by~$\langle a,x\rangle=\sum_{i=1}^n a_i x_i$.
Every Boolean function $f\colon\F_2^n\to\F_2$ has a~unique representation as~a~multilinear polynomial over $\F_2$; we~write $\deg(f)$ for its algebraic degree (with constants having degree~$0$).

\paragraph{Affine subspaces.} A~map $T\colon\F_2^n\to\F_2^m$ is~\emph{affine} if~each of~its coordinate functions has degree at~most~$1$, that~is, $T(x)=Mx+u$ for some matrix $M\in\F_2^{m\times n}$ and vector $u\in\F_2^m$.
An~\emph{affine subspace} of~$\F_2^n$ of~dimension~$k$ is~a~set of~the form $V=u+W$, where $u\in\F_2^n$ and $W\subseteq\F_2^n$ is~a~$k$-dimensional linear subspace.
We~write $V-V=W$ for its underlying linear subspace of~directions, and $T|_V$ for the restriction of~a~map~$T$ to~$V$.

\paragraph{Boolean circuits.}
A~\emph{Boolean circuit} over a~basis $\Omega\subseteq B_2$ computing a~function $F=(F_1,\ldots,F_m)\colon\F_2^n\to\F_2^m$ is~a~directed acyclic graph whose sources are labeled by~input variables $x_1,\ldots,x_n$ and constants, whose internal vertices, called \emph{gates}, are labeled by~operations from $\Omega$, and which has $m$ designated output vertices computing $F_1,\ldots,F_m$.
We~follow the standard convention that negations can be placed on~wires.
The \emph{multiplicative complexity} $\MC(F)$ of~$F\colon\F_2^n\to\F_2^m$ is~the minimum number of~AND gates in~a~circuit over $\{\land,\oplus\}$ computing~$F$.

\paragraph{Directional derivatives.}
For a~Boolean function $f\colon\F_2^n\to\F_2$ and a~direction $h\in\F_2^n$, the \emph{directional derivative} of~$f$ in~direction~$h$ is~the function $D_h f\colon\F_2^n\to\F_2$ defined by~$D_h f(x)=f(x)+f(x+h)$.
For integers $n\ge1$ and $1\le k\le n$, a~function $f\colon\F_2^n\to\F_2$ is~a~\emph{$k$-directional affine disperser}~\cite{GPT22} if~for every affine subspace $V\subseteq\F_2^n$ with $\dim V\ge k$ and every nonzero direction $h\in V-V$, the derivative $D_h f$ is~nonconstant on~$V$.
We~use the following explicit construction of~directional affine dispersers.

\begin{theorem}[{\cite[Theorem~8]{LZ24}}]
\label{thm:explicit-disperser}
	There exists an~explicit polynomial-time computable family of~Boolean functions $f_n\colon\F_2^n\to\F_2$ such that $f_n$ is~an~$O(\log n)$-directional affine disperser.
\end{theorem}

\section{Multiplicative Complexity of Directional Affine Dispersers}
\label{sec:circuit-lower-bound}

In~this section, we~prove \Cref{thm:intro-circuit} and \Cref{cor:intro-multioutput}.

\subsection{Single-Output Lower Bound}
\label{sec:single-output}

As~a~warm-up, we~first recall the standard affine-restriction lemma for Boolean circuits and show how it~yields $\MC(f)\ge n-k+1$ for $k$-directional affine dispersers.

\begin{lemma}[{\cite{BP08}}]
	\label{lem:affine-restriction}
	Let $f\colon\mathbb{F}_2^n\to\mathbb{F}_2$ have multiplicative complexity
	$s$, where $0\leq s\leq n$. Then there exists an affine subspace
	$V\subseteq\mathbb{F}_2^n$ of dimension $n-s$ such that $f|_V$ is affine.
\end{lemma}
\begin{proof}
	Take a~circuit computing~$f$ with $s$ AND gates and eliminate them one by~one in~topological order (from inputs to~outputs), starting with $V=\F_2^n$.
	At~each step, the first remaining AND gate computes $A(x)B(x)$ for affine functions $A,B$ on~$V$.
	If~$A|_V$ is~constant, then $A(x)B(x)$ is~already affine on~$V$; otherwise, replacing $V$ with $V\cap\{x\colon A(x)=0\}$ turns the gate into~$0$ and decreases $\dim V$ by~$1$.
	After all $s$ AND gates are eliminated, $f$ is~affine on~$V$ and $\dim V\ge n-s$.
\end{proof}

\begin{corollary}
\label{cor:basic-lower-bound}
	If~$f\colon\F_2^n\to\F_2$ is~a~$k$-directional affine disperser, then $\MC(f)\ge n-k+1$.
\end{corollary}
\begin{proof}
	Let $s=\MC(f)$.
	If~$s>n$, then~$s\geq n-k+1$ holds immediately since~$k\geq1$, so~assume~$s\leq n$.
	By \Cref{lem:affine-restriction}, there is an affine subspace $V$ of
	dimension $n-s$ on which $f$ is affine. Thus
	$f(x)=\langle a,x\rangle+b$ for all $x\in V$, for some
	$a\in\mathbb{F}_2^n$ and $b\in\mathbb{F}_2$.
	Then for any $h\in V-V$,
	\begin{align*}
	  D_h f(x)&=f(x)+f(x+h)\\
			   &=\langle a,x\rangle+b+\langle a,x+h\rangle+b
				 =\langle a,h\rangle.
	\end{align*}
	The value $\langle a,h\rangle$ is constant, independent of $x$. Since $f$ is~a~$k$-directional affine disperser, $n-s<k$, and therefore~$s\geq n-k+1$.
\end{proof}

To~improve the $n-k+1$ bound of~\Cref{cor:basic-lower-bound}, we~decompose an~optimal circuit for~$f$ into its first $n-k$ AND gates and its remaining $r=\MC(f)-(n-k)$ AND gates.
Our goal will be~to~show that $r$ cannot be~too small~-- specifically, $r\ge n/2$~-- which gives $\MC(f)=n-k+r\ge\frac{3}{2}n-k$.

\begin{lemma}
\label{lem:circuit-decomposition}
	Let $f\colon\F_2^n\to\F_2$ be~a~$k$-directional affine disperser, and put $r=\MC(f)-(n-k)$.
	Then~there exist functions~$T\colon\mathbb{F}_2^n\to\mathbb{F}_2^{2r}$, $c\colon\mathbb{F}_2^n\to\mathbb{F}_2$, and~$S\colon\mathbb{F}_2^{2r}\to\mathbb{F}_2$ such that
	\[ f(x)=c(x)+S(T(x))\quad\text{for all }x\in\F_2^n\qquad\text{and}\qquad\MC(T,c)\le n-k, \]
	where~$(T,c)\colon\mathbb{F}_2^n\to\mathbb{F}_2^{2r+1}$ denotes the~combined map~$x\mapsto(T(x),c(x))$.
\end{lemma}

\begin{proof}
	By~\Cref{cor:basic-lower-bound}, $r\ge1$.
	Fix an~optimal circuit for~$f$, and denote its first $n-k$ AND gates (in~topological order) by~$u_1,\ldots,u_{n-k}$ and the remaining ones by~$g_1,\ldots,g_r$.
	By~induction on~the circuit, every wire computes a~function of~the form $\ell(x)+\sum_j\gamma_jg_j(x)$, where $\ell$ is~an~affine combination of~$x_1,\ldots,x_n,u_1,\ldots,u_{n-k}$ and $\gamma_j\in\F_2$.
	In~particular, for some such affine combinations $a_i,b_i,c$ and coefficients $p_{ij},q_{ij},\delta_j\in\F_2$,
	\[ g_i=\Big(a_i+\sum_{j<i}p_{ij}g_j\Big)\Big(b_i+\sum_{j<i}q_{ij}g_j\Big)\quad \text{for all $i\in[r]$}\qquad\text{and}\qquad f=c+\sum_{j=1}^r\delta_jg_j. \]
	Let $T=(a_1,b_1,\ldots,a_r,b_r)$. The map $(T,c)$ can be~computed using only $u_1,\ldots,u_{n-k}$ and XOR gates, so~$\MC(T,c)\le n-k$.
	Let $S\colon\F_2^{2r}\to\F_2$ be~the function computed by~the upper part of~the circuit when $a_1,b_1,\ldots,a_r,b_r$ are replaced by~new input variables: $S$ evaluates $g_1,\ldots,g_r$ in~order by~the formulas above and outputs $\sum_j\delta_jg_j$.
	Substituting $T(x)$ for these variables recovers $g_1(x),\ldots,g_r(x)$, hence $f(x)=c(x)+S(T(x))$.
\end{proof}

To~see how \Cref{lem:circuit-decomposition} yields a~lower bound on~$r$, suppose that the circuit is~too small, namely $2r<n$.
By~the pigeonhole principle, there exist distinct inputs $a,b\in\F_2^n$ with $T(a)=T(b)$.
If~we~can find a~$k$-dimensional affine subspace $V\subseteq\F_2^n$ containing both $a$ and~$b$ on~which $(T,c)$ is~affine, then shifting any $x\in V$ by~$h=a-b\in V-V$ does not change $T(x)$, because $T|_V$ is~affine and $T(a)=T(b)$.
Consequently, the entire upper part $S(T(x))$ cancels in~the directional derivative $D_hf(x)=f(x)+f(x+h)$, leaving only $c(x)+c(x+h)$, which is~constant on~$V$~-- contradicting that $f$ is~a~$k$-directional affine disperser.
The next lemma gives such a~subspace by~strengthening \Cref{lem:affine-restriction} to~preserve any given pair of~points $a,b$.

\begin{lemma}
\label{lem:pair-preserving-restriction}
	Let $T\colon\F_2^n\to\F_2^d$ satisfy $\MC(T)\le n-k$ for $1\le k\le n$.
	For any $a,b\in\F_2^n$, there exists an~affine subspace
	$V\subseteq\F_2^n$ of~dimension~$k$ containing both $a$ and~$b$
	such that $T|_V$ is~affine.
\end{lemma}
\begin{proof}
	We proceed by induction on $k$.
	For $k=n$, the circuit has no AND gates, so $T$ is affine on $\mathbb{F}_2^n$.

	For the step from $k+1$ to $k$, take a minimum circuit computing $T(x)$
	and let its first AND gate $g$
	compute $A(x)B(x)$, where $A,B$ are affine functions of $x$.
	Depending on~the values of~$A$ and~$B$ at~$a$ and~$b$, we~define an~affine subspace $H\subseteq\F_2^n$ containing both $a$ and~$b$ and an~affine function $L$ that agrees with $g(x)=A(x)B(x)$ on~$H$:
	\begin{itemize}
		\item If~$A(a)=A(b)=\alpha$, take $H=\{x\colon A(x)=\alpha\}$ and $L=\alpha B$.
		\item If~$B(a)=B(b)=\beta$, take $H=\{x\colon B(x)=\beta\}$ and $L=\beta A$.
		\item If~$A(a)=B(a)$ and $A(b)=B(b)$, take $H=\{x\colon A(x)=B(x)\}$ and $L=A$.
		\item If~$A(a)+B(a)=A(b)+B(b)=1$, take $H=\{x\colon A(x)+B(x)=1\}$ and $L=0$.
	\end{itemize}
	Let $U(x)$ be the function computed by the circuit obtained by replacing
	$g$ with $L$. Then $\MC(U)\leq n-k-1$, so by induction there is a
	$(k+1)$-dimensional affine space $V'$ containing $a,b$ on which $U$ is affine.
	Set $V=V'\cap H$. Since $H$ is defined by one affine equation and contains
	$a,b$, we have $a,b\in V$ and $\dim V\geq k+1-1=k$.
	On $V$, we have $T(x)=U(x)$, so $T$ is affine there.
\end{proof}

Combining \Cref{lem:circuit-decomposition,lem:pair-preserving-restriction} now yields our main lower bound.

\circuitlowerbound*
\begin{proof}
	By~\Cref{lem:circuit-decomposition}, put~$r=\MC(f)-(n-k)\geq1$ and~write~$f(x)=c(x)+S(T(x))$ for~all~$x\in\mathbb{F}_2^n$, where~$T\colon\mathbb{F}_2^n\to\mathbb{F}_2^{2r}$, $c\colon\mathbb{F}_2^n\to\mathbb{F}_2$, and~$S\colon\mathbb{F}_2^{2r}\to\mathbb{F}_2$ satisfy~$\MC(T,c)\le n-k$.

	Suppose toward a~contradiction that~$2r<n$.
	By the pigeonhole principle, there are distinct
	$a,b\in\mathbb{F}_2^n$ with $T(a)=T(b)$.
	By~\Cref{lem:pair-preserving-restriction} applied to~the~$(2r+1)$-output map~$(T,c)\colon\mathbb{F}_2^n\to\mathbb{F}_2^{2r+1}$, there is~a~$k$-dimensional affine space~$V$ containing~$a,b$ on~which $(T,c)|_V$ is~affine.
	Hence both~$T|_V$ and~$c|_V$ are~affine, so~there exist~$M\in\mathbb{F}_2^{2r\times n}$, $u\in\mathbb{F}_2^{2r}$, $w\in\mathbb{F}_2^n$, and~$\beta\in\mathbb{F}_2$ such that~$T(x)=Mx+u$ and~$c(x)=\langle w,x\rangle+\beta$ for~all~$x\in V$.
	Since $a-b\in V-V$, we have $x+a-b\in V$ for every $x\in V$, and
	\begin{align*}
	  T(x)&=T(x)+T(a)-T(b)\\
		  &=Mx+u+M(a-b)\\
		  &=M(x+a-b)+u=T(x+a-b).
	\end{align*}
	Consequently, for every $x\in V$,
	\begin{align*}
	  D_{a-b}f(x)&=c(x)+S(T(x))+c(x+a-b)+S(T(x+a-b))\\
				 &=c(x)+c(x+a-b)=\langle w,a-b\rangle.
	\end{align*}
	Since~$a-b\ne0$, $\dim V=k$, and~$\langle w,a-b\rangle$ is~constant on~$V$, this contradicts the assumption that
	$f$ is a $k$-directional affine disperser.
	Thus~$2r\ge n$, so~$r\ge n/2$ and therefore
	\[ \MC(f)=n-k+r\ge\frac{3}{2}n-k. \]

	For the explicit family, applying this bound to~the $O(\log n)$-directional affine dispersers $f_n$ from \Cref{thm:explicit-disperser} gives $\MC(f_n)\ge\frac{3}{2}n-O(\log n)$.
	\end{proof}

\subsection{Multi-Output Lower Bound}
\label{sec:multi-output}

We~now deduce \Cref{cor:intro-multioutput} from \Cref{thm:intro-circuit} by~combining an~output-elimination step (see e.g.~\cite{BF18}) with restrictions to~affine hyperplanes.

\multioutputlowerbound*
\begin{proof}
	Let $s=\MC(F)$ and fix an~optimal circuit for~$F$ with AND gates $g_1,\ldots,g_s$ listed in~reverse topological order, so~that no~$g_j$ depends on~$g_1,\ldots,g_{j-1}$.
	Every wire in the circuit computes an~affine function of~$x$ plus a~linear combination of~$g_1,\ldots,g_s$. In~particular, $F_i=A_i+\sum_{j=1}^s c_{ij}g_j$ for affine functions $A_i$ and coefficients $c_{ij}\in\F_2$.
	Hence, for every $\lambda\in\F_2^n$,
	\[ (\lambda\cdot F)(x)=\langle\lambda,x\rangle f(x)=\sum_{i=1}^n\lambda_iA_i+\sum_{j=1}^s\Big(\sum_{i=1}^n\lambda_ic_{ij}\Big)g_j(x). \]

	For $\lambda\ne0$, let $H_\lambda=\{x\colon\langle\lambda,x\rangle=1\}$ be~the affine hyperplane. On~$H_\lambda$, the function $\lambda\cdot F$ coincides with~$f$.
	Since $\dim H_\lambda=n-1\ge k$, the restriction of~$f$ to~$H_\lambda$ is~a~$k$-directional affine disperser on~$n-1$ variables; in~particular, $\lambda\cdot F$ is~not affine (otherwise $D_hf$ would be~constant on~$H_\lambda$ for every $h\in H_\lambda-H_\lambda$).

	\emph{Step 1: $s\ge n$.}
	Consider the linear map $\lambda\mapsto\big(\sum_i\lambda_ic_{ij}\big)_{j\in[s]}$ from $\F_2^n$ to~$\F_2^s$.
	If~it sent some $\lambda\ne0$ to~zero, then $\lambda\cdot F=\sum_i\lambda_iA_i$ would be~affine, which is~impossible.
	Hence the map is~injective, and $s\ge n$.

	\emph{Step 2: $\MC(\lambda\cdot F)\le s-n+1$ for some $\lambda\ne0$.}
	Requiring $\sum_i\lambda_ic_{ij}=0$ for the first $n-1$ gates $j=1,\ldots,n-1$ gives $n-1$ homogeneous linear equations in~$n$ unknowns, so~there is~a~nonzero solution~$\lambda$.
	Then $\lambda\cdot F$ is~an~affine function plus a~linear combination of~$g_n,\ldots,g_s$, and these gates do~not depend on~$g_1,\ldots,g_{n-1}$.
	Hence, after removing $g_1,\ldots,g_{n-1}$, the remaining circuit still computes $g_n,\ldots,g_s$, and $\lambda\cdot F$ can be~obtained by~XORing some of~their outputs with the affine function~$\sum_i\lambda_iA_i$. This uses $s-n+1$ AND gates.

	\emph{Step 3: $\MC(\lambda\cdot F)\ge\frac{3}{2}(n-1)-k$.}
	Pick $i$ with $\lambda_i=1$.
	Substituting $x_i=1+\sum_{j\ne i}\lambda_jx_j$ into a~circuit for~$\lambda\cdot F$ requires only XOR gates and yields a~circuit in~the remaining $n-1$ variables computing the restriction of~$f$ to~$H_\lambda$, since $\langle\lambda,x\rangle=1$ after the substitution.
	As~shown above, this restriction is~a~$k$-directional affine disperser on~$n-1$ variables, so~\Cref{thm:intro-circuit} gives $\MC(\lambda\cdot F)\ge\frac{3}{2}(n-1)-k$.

	Combining Steps~2 and~3 gives $s-n+1\ge\frac{3}{2}(n-1)-k$, that~is, $\MC(F)=s\ge\frac{5}{2}(n-1)-k$.

	For the explicit family, applying this bound to~the $O(\log n)$-directional affine dispersers $f_n$ from \Cref{thm:explicit-disperser} yields $F_n(x)=(x_1 f_n(x),\ldots,x_n f_n(x))$ with $\MC(F_n)\ge\frac{5}{2}n-O(\log n)$.
\end{proof}

\section*{AI~Methodology}
\label{sec:ai-methodology}

We~follow the recommendations of~the working group report~\cite{AITCS26} and~use its template for this section.

\begin{flushleft}
	\renewcommand{\arraystretch}{1.3}
	\begin{tabular}{@{}l@{\qquad}c@{}}
		\textbf{Activity} & \textbf{AI used} \\
		Asking the research question & No \\
		Coming up with the approach & Yes \\
		Proof development & Yes \\
		Writing and exposition & Yes \\
		Checking for bugs & Yes \\
		Other supporting tasks & Yes \\
	\end{tabular}
\end{flushleft}

\paragraph{Details (elaborating on~the points above).}
Using GPT-6.2~Astra, we~first obtained an~explicit lower bound of~$n+\Omega(\sqrt{\log n})$ on~multiplicative complexity by~a~completely different method.
Through extensive further work with AI~agents, we~developed the approach presented in~\Cref{thm:intro-circuit}.
The multi-output lower bound (\Cref{cor:intro-multioutput}) was obtained later while writing the manuscript, once we~noticed that \Cref{thm:intro-circuit} easily extends to~multi-output functions.

We~used Claude Opus~5.5 and Gemini~Neon to~assist with writing the paper.

\bibliographystyle{alpha}
\bibliography{refs}

\end{document}